# Photonic-electronic heterogeneous computing server for mixed-precision AI inference

Fangchen Hu[1,3], Ziqiang He[1,3], Yisheng Fang[1,3], Yuan Li[1,3], Peng Zou[1,*], Songcheng Zhou[1], Yingshan Shi[1], Aoxue Wang[1], Hui Lin[1], Zhipei Wang[1], Yiheng Zhao[1], Shiyue Hua[2], Shanshan Yu[2], Haiwen Cai[1,*], Wei Chu[1,*] and Ruxin Li[1,*]

[1] *Zhangjiang Laboratory, Shanghai 201210, China*

[2] *Shanghai Xizhi Technology Co., Ltd., Shanghai 201210, China*

[3] *These authors contribute equally*

[*] *Corresponding author. zoupeng@zjlab.ac.cn, caihw@zjlab.ac.cn, chuwei@zjlab.ac.cn, lirx@zjlab.ac.cn*

## Abstract

**The growing computational demands of artificial intelligence favor lower-precision computing, yet limited analogue precision has hindered photonic acceleration of deep models. We for the first time implemented a photonic-electronic computing server combining high-precision graphics processors with 4-bit integer photonic processors operating at 1 GHz. The server exploits mixed-precision matrix-vector multiplication by processing error-sensitive and error-tolerant partitions electronically and optically in parallel. With photonics handling over half of the matrix-vector workload, the server achieved near-electronic accuracy on a 1.63-billion-parameter model across visual and multimodal tasks. A hardware-calibrated digital twin extended our server to text-to-image generation and language inference with models of up to 32.76 billion parameters with 75% photonic allocation. These results establish a route towards scalable, low-latency photonic acceleration of artificial intelligence.**

**Keywords:** photonic computing, artificial intelligence, silicon photonics, heterogeneous computing, large-scale AI models

# Introduction

Large-scale artificial intelligence (AI) models has greatly expanded their capabilities across science and industry (*1–5*), They learn universal representations and rapidly entered everyday life as companions, advisors and significant sources of knowledge (*6, 7*). Serving larger models increases demand for computation, memory and energy resources (*8, 9*). These pressures on AI infrastructure are driving a shift towards low-precision inference, using fewer data bits to reduce memory use and speed up computation (*10, 11*). This shift is evident in NVIDIA’s graphics processing units (GPUs), which have added support for 4-bit inference that cuts memory use to a third of that required at 16 bits alongside a thirty-fold rise in peak computing performance (*12*). Meanwhile, this shift creates an opportunity for integrated photonic accelerators to perform large-scale matrix-vector multiplications (MVMs) for AI inference with low latency (*13, 14*). Light can execute multiplication and accumulation simultaneously as it propagates through a photonic circuit, reducing the need to move intermediate results repeatedly (*14*).

However, present photonic processors struggle to deploy deep AI models for complex tasks owing to limited analogue precision (Fig.1A). Deep AI inference amplifies computational errors from photonic hardware that eventually degrade inference accuracy (*15, 16*). For example, when directly deployed on the Lightmatter’s photonic processor with a $128 \times 128$ photonic tensor core (PTC), an 18-layer ResNet with 11.6 million parameters suffered from performance degradation of 19.8 percentage points compared to the 32-bit floating-point (FP32) baseline (*13*). Moreover, modern AI models increasingly rely on deep Transformer architectures with billions of parameters and hundreds of layers (*17*). To eliminate the gap between hardware supply and model requirement, previous studies have resorted to hardware-aware retraining (*18, 19*) and hardware-model co-design (*16, 20, 21*), extending photonic inference to models with up to hundreds of layers (Supplementary Table 1). Yet, adapting AI models to specialized hardware compromises compatibility with the established AI ecosystem.

Here, we for the first time implemented a photonic-electronic heterogeneous computing server (Fig.1B,C), a universal computing platform designed for deep photonic AI inference without model retraining. This server combines high-precision graphics processing units (GPUs) with photonic processing units (PPUs) that perform 4-bit integer (INT4) operations at 1GHz. Their seamless combination for heterogeneous computing is enabled by mixed-precision MVM that assigns error-sensitive partitions of MVM to high-precision GPUs and the remaining partitions to PPUs for parallel acceleration (Fig. 1D). This mixed-precision abstraction makes effective computational precision configurable independently of the photonic processor’s native precision. Adjusting the allocation of workload between GPUs and PPUs can balance the accuracy requirement and latency benefits. With PPUs executing over 50% of MVM workload, the server achieves near-electronic precision performance on a multimodal model with up to 1.63-billion-parameter and 188 linear layers. This performance is demonstrated across diverse tasks spanning 2D visual processing, 3D scene construction and visual-language understanding. To demonstrate the capability of our server towards scalable models and more complex tasks, we extended our evaluation using a hardware-calibrated digital twin. With PPUs handling over 75% of the MVM workload, the digital twin predicts that the server can deploy a 5.37-billion-parameter multimodal model for text-to-image generation and a 32.76-billion-parameter language model for long-text inference. Under compute constraints, our heterogeneous architecture is predicted to achieve lower MVM latency than conventional GPU-only parallel architectures by scaling photonic core parallelism and increasing PPUs allocation. Our work demonstrates a practical route for transforming low-precision photonic computing into a scalable computing resource within the existing AI ecosystem, paving the way towards low-latency AI infrastructure.

## Mixed-precision MVM abstraction

Modern Transformer-based AI inference relies heavily on matrix-vector multiplications (MVMs), which dominate the arithmetic in attention and feed-forward projections (*10, 22, 23*).While photonic acceleration of MVMs is challenged by low computing precision due to analogue imperfections (Supplementary Note 3), protecting a small subset of sensitive weights can substantially reduce quantization error (*24*). Our Hessian-based analysis on the large Vision Transformer (ViT-Large) model reveals that the effect of weight quantization on the MVM output varies markedly across weight columns (Supplementary Note 1 and Supplementary Fig. S5). This motivates our mixed-precision approach: the GPU protects the most error-sensitive columns by computing them at high precision, and the remaining computation is offloaded to the PPU for parallel acceleration.

The workload allocation is implemented via column-wise partitioning along the reduction dimension. For each selected linear layer $l$, we rerank the weight columns by sensitivity and split the reranked matrix at the boundary determined by the prescribed GPU allocation ratio $p_{\text{gpu}}$ (Fig. 2B). The most sensitive columns form the GPU submatrix $\mathbf{W}_{\text{gpu}}^{(l)}$, with the remainder assigned to the PPU as $\mathbf{W}_{\text{ppu}}^{(l)}$. After applying the same split to the input vector into subvectors $\mathbf{x}_{\text{gpu}}^{(l)}$ and $\mathbf{x}_{\text{ppu}}^{(l)}$, both processors compute their partial outputs in parallel. The PPU operands are quantized (Q) to INT4 to perform the photonic MVM ($\text{P}_{\text{mvm}}$), then digital outputs are dequantized (Q') to FP32. A crucial alignment operation ($\text{A}_l$) is then applied to calibrate the photonic output distribution before it is element-wise summed with the GPU partial output. These procedures are summarized in equation as

$$\mathbf{y}_{\text{mix}}^{(l)} = \mathbf{y}_{\text{ppu}}^{(l)} + \mathbf{y}_{\text{gpu}}^{(l)} = \text{A}_l \text{Q}'[\text{P}_{\text{mvm}}(\text{Q}(\mathbf{W}_{\text{ppu}}^{(l)}), \text{Q}(\mathbf{x}_{\text{ppu}}^{(l)}))] + \mathbf{W}_{\text{gpu}}^{(l)} \mathbf{x}_{\text{gpu}}^{(\text{l})} \tag{1}$$

The detailed formulation is provided in Supplementary Note 2. The mixed-precision strategy is entirely training-free and the workload division is inherently compatible with tensor parallelism (TP) for distributed large language model (LLM) inference (*25*). Moreover, on fixed hardware, the GPU allocation ratio $p_{\text{gpu}}$ provides an additional degree of freedom to balance photonic workload with task-specific accuracy requirements.

## Hardware implementation

We implement this architecture on a 4U rack-mounted server comprising two mixed-precision processing units (MPPUs). Each MPPU pairs a photonic processing unit (PPU) with a GPU.(Fig.

1E). Within each MPPU, the PPU serves as a co-processor, processing INT4 operands in parallel with FP32 computation on the GPU. Each PPU contains a native $128 \times 128$ photonic tensor core (PTC) (*14*), with large MVMs tiled to fit this core.

The system operates through a tightly coupled, heterogeneous data flow. The digitized PTC outputs are buffered in PPU's static random-access memory (SRAM) and returned to the paired GPU through the Peripheral Component Interconnect Express (PCIe) root complex of the central processing unit (CPU). The GPU then dequantizes these values, applies the alignment operation, and adds them elementwise to the FP32 partial output. The combined output feeds the subsequent operations in the original inference graph, while non-MVM operations, such as softmax and layer normalization, executed entirely on the GPU. The host CPU coordinates execution, and the network interface card (NIC) handles inference requests and results. During offline deployment, the server uses a small set of unlabeled calibration data to obtain the weight allocation strategy and alignment parameters without retraining, storing them for online inference. To mitigate limited PPU SRAM capacity, intermediate activations are temporarily staged on host solid-state drives (SSDs) and prefetched for the next layer. The PTC operation and server specifications are detailed in Methods and Supplementary Fig. S1.

## Mixed-precision deployment and inference

We validate the mixed-precision mechanism by deploying ViT-Large for CIFAR-100 classification on the heterogeneous server. We selected 96 cascaded linear transformations across 24 transformer blocks, covering Q, K, V (query, key, value) projections, output projections of attention and the two fully connected layers in each feed-forward network (Fig. 2A). The allocation assigns the most error-sensitive weight columns to GPU, while alignment corrects systematic shifts in the photonic partial outputs (schematically illustrated in Supplementary Fig. S2B). To guide this allocation, we estimate column sensitivity using the current layer’s weight quantization errors and the calibration activations that reflect quantization errors and simulated photonic noise propagated from preceding layers (Fig. 2B and Supplementary Notes 1 and 2). For each prescribed GPU allocation ratio $p_{\text{gpu}}$, the same ratio are applied across all selected layers.

In the schematic simulation (Supplementary Fig. S2B), alignment brought the mean error from +1.97 for pure INT4 and +0.97 for INT4 + FP32 to approximately zero. The respective standard deviations fell from 3.12 to 1.30 and from 2.59 to 1.04. For proof of concepts, we first perform four single-layer MVM configurations using the hardware-calibrated digital twin. In the pure INT4 configuration, enabling alignment significantly reduce the mean output error from +0.312 to −0.0046 by correcting systematic shifts. With alignment enabled in both configurations, assigning half of the MVM workload to the GPU reduced the standard deviation of the total output error from 1.49 to 1.05 (Supplementary Fig. S2C-F).

In deep physical inference, we demonstrate that mixed-precision allocation effectively suppresses error accumulation. Running all selected MVMs on the PPU ($p_{\text{gpu}}$=0%) caused errors to grow with network depth, leaving classification near chance (0.32%) despite alignment . By increasing the GPU allocation ratio to 50%, the error distributions narrowed substantially across representative blocks (Fig. 2C-E and Supplementary Note 3). Normalized top-1 accuracy rose from 0.32% to 96.7% with half of the MVM workload still executed on the PPU. Furthermore, long-term characterization over a 90-hour observation window confirms the physical robustness of the PPU, with relative mean shifts bounded within 1.64%, and the task-level accuracy remains highly repeatable across nine independent hardware runs. (Supplementary Note 4 and Supplementary Fig. S6 and Supplementary Fig. S7).

## Deep visual and multimodal inference on hardware

Our heterogeneous server generalizes across diverse, complex tasks without hardware-aware retraining. Beyond classification, we deployed models for image segmentation, object detection, monocular 3D reconstruction, and vision-language understanding (Fig. 3A). For the segmentation, detection and reconstruction models, the sensitivity to INT4 quantization varied across input columns (Supplementary Fig. S3), allowing the layer-specific rankings to assign the most critical columns to FP32 computation on the GPU.

Dense prediction tasks demonstrate that mixed-precision allocation recovers severe accuracy losses. In segmentation (ViT-Segmenter, 0.307-billion parameters), running purely on the PPU led to near-zero intersection over union (IoU) of 0.6% for low-contrast targets. By assigning 25% of the workload to the GPU ($p_{\text{gpu}} = 25\%$), the PPU executed 75% of the selected MVM workload while IoU surged to 80.0% (Fig.3B). The mean IoU against ground-truth masks across 65 images then reached 93.00%, compared with 94.94% for FP32 inference (Fig. 3D, top). Increasing $p_{\text{gpu}}$ from 25% to 50% further reduce the across-image standard deviation of IoU. Median bounding-box IoU reached ~80% at 25% GPU allocation and approached the FP32 reference (89%) at 50%.

Object detection required the model to recognize and localize individual instances in scenes with small or overlapping objects and multiple classes (Fig. 3C). For object detection (ViTDet, 0.328-billion parameters), the IoU in the horse-and-rider scene rose from 0% with PPU-only execution to 45.6% at $p_{\text{gpu}}=25\%$ and 90.1% at 50%. Across the evaluation set, median bounding-box IoU approaches the FP32 reference (89%) for FP32 at $p_{\text{gpu}}$ of 50% (Fig. 3D, bottom).

Beyond locating objects, the system effectively estimates continuous 3D geometry and supports multimodal generation. Monocular 3D reconstruction estimates continuous scene depth and local surface orientation across the image. At $p_{\text{gpu}} = 50\%$, the 0.331-billion-parameter MoGe-2 model produced depth and surface-normal maps closely matching FP32 predictions (Fig. 3E). Across 150 images from the Dense Depth for Automated Driving (DDAD) and Dense Indoor and Outdoor Depth (DIODE) datasets, the median scale-invariant depth relative error was 5.44%, and the median local point-map relative error was 3.19%. The median local point-map inlier ratio was 99.08%, and the median surface-normal angular difference was 6.73°. All four metrics used the corresponding FP32 predictions as the reference (Fig. 3G). Predictions from successive video frames illustrate how the depth and surface-normal maps evolve as the viewpoint changes (Fig. 3F).

Extending to vision-language understanding, we deployed a 1.63-billion-parameter model combining a SigLIP2-Base vision encoder, a visual projector and Qwen2.5-1.5B, with 40 transformer blocks across the vision and language backbones (Supplementary Table 2). Assigning half of the MVM workload to the PPU yielded a 48.4% exact-match score for visual question answering (VQA), compared with 62.5% for bfloat16 (BF16) inference (Fig. 3H, I).

## Server scalability

Increasing model scale can extend the complexity of inference tasks, for example, from conversation and image generation to long-context language inference (Fig.4A). While the limited PPU SRAM restricts direct hardware deployment of massive models, a hardware-calibrated digital twin extends our evaluation beyond the prototype's physical memory limits. The digital twin is developed to integrate behavioral models of various device-level imperfections, thus accurately capture the analogue characteristics of the PPU. This twin faithfully reproduces the measured mean MVM response and output variability (Supplementary Fig. S8). It also showed overall agreement with hardware inference for segmentation, detection and three-dimensional reconstruction. For example, Pearson correlations between digital-twin and hardware results ranged from 0.836 to 0.969 across 3D reconstruction metrics at $p_{\mathrm{gpu}} = 50\%$ (Supplementary Fig. S4).

Digital twin simulations confirm the viability of photonic inference for large-scale generative and language models.For text-to-image generation, the 5.37-billion-parameter PixArt-α-DMD model at 25% GPU allocation maintained high fidelity and generated images matching prompt semantics (Fig.4B, C). The Human Preference Score v2.1 across 100 generated images was 0.281, compared with 0.295 for the FP32 reference. For images generated from 5000 COCO captions, the Fréchet inception distance (FID) was 41.4, compared with 42.8 for FP32 inference

For language modelling, we deployed Qwen2.5-32B with 64 transformer blocks, performing question answering and code generation tasks. Results are shown in figure 4D and e. Strikingly, larger models are more resilient to photonic errors.. On WikiText-2, the lowest GPU allocation keeping perplexity within 1 point above the 16-bit floating-point (FP16) baseline dropped from ~70% for Qwen2.5-1.5B to just 20% for Qwen2.5-32B. Consequently, the 32B model could assign

~80% of the selected MVM workload to the photonic branch (Fig.4E).

Hardware scaling further amplifies the latency advantage of our heterogeneous computing server. The modeled computation advantage of a photonic tensor core (PTC) over an A100 GPU widens as the core scales with the matrix (Fig. 4F and Supplementary Note 6). While a fixed 128×128 PTC retains a computation advantage for a 4096×4096 MVM through tiled execution (Supplementary Fig. S9), distributing workloads across multiple PTCs yields massive parallelism (Fig. 4G). For a 4096×4096 MVM with locally available operands, a GPU-PPU pair with four PTCs and $p_{\mathrm{gpu}}$=10% reduces the modelled completion time, including result return and reduction, from 2.77 µs for two A100 GPUs to 0.50 µs, achieving a 5.53-fold speed-up (Fig. 4H).

## Discussion

Photonic-electronic heterogeneous computing removes the depth limitations of finite-precision photonic hardware for AI inference. By dynamically adjusting the photonic share of the MVM workload on fixed hardware, we deployed a 1.63B-parameter multimodal model without retraining, with digital twins validating scalability to 32B models. Unlike prior integrated photonic accelerators limited to shallow networks or specific tasks, our architecture bridges analogue physics with digital AI ecosystems.

Overcoming the memory hierarchy bottleneck is critical for system-level latency and energy efficiency advantages.. The current prototype's limited PPU memory requires repeated transfers through host that dominate inference latency. While the core-energy model favors INT4 photonic computation over A100 FP16/FP32, realizing end-to-end gains requires keeping weights and activations resident locally (Supplementary Note 7, Supplementary Fig. S10 and Supplementary Table 3). Future implementations could leverage stacked high-bandwidth memory (HBM) close to the PPU and 3D packaging and hybrid bonding to provide wider, shorter memory interfaces, increasing bandwidth, lowering the energy per bit transferred and eliminating host traffic.

Finer-grained allocation and scheduling will further optimize the critical path. Future software-hardware co-design could assign individual weights based on element-wise sensitivity rather than entire columns, provided the partition executes efficiently. Furthermore, overlapping fused dequantization, calibration, and addition with the computation of subsequent blocks could hide post-processing time. Testing these architectural and scheduling improvements against a GPU-only baseline at matched task accuracy and batch size will be essential to fully quantify the end-to-end gains of photonic co-processors in cloud inference.

## References and Notes

1 Noy, S. & Zhang, W. Experimental evidence on the productivity effects of generative artificial intelligence. Science 381, 187-192 (2023). https://doi.org/10.1126/science.adh2586

2 Wang, X. et al. A pathology foundation model for cancer diagnosis and prognosis prediction. Nature 634, 970-978 (2024). https://doi.org/10.1038/s41586-024-07894-z

3 Asai, A., He, J., Shao, R. et al. Synthesizing scientific literature with retrieval-augmented language models. Nature 650, 857-863 (2026). https://doi.org/10.1038/s41586-025-10072-4

4 Li, G., An, L., Yang, W. et al. Integrated biotechnological and AI innovations for crop improvement. Nature 643, 925-937 (2025). https://doi.org/10.1038/s41586-025-09122-8

5 Xiao, C. et al. Densing law of LLMs. Nature Machine Intelligence 7, 1823-1833 (2025). https://doi.org/10.1038/s42256-025-01137-0

6 Chatterji, A. et al. How people use ChatGPT. NBER Working Paper 34255 (2025). https://doi.org/10.3386/w34255

7 Teixeira, A. S., Shergill, S. S. & Laban, G. Human-AI interactions reshape the self and our social networks. Nature Machine Intelligence 8, 858-859 (2026). https://doi.org/10.1038/s42256-026-01248-2

8 Gholami, A. et al. AI and Memory Wall. IEEE Micro 44, 33-39 (2024). https://doi.org/10.1109/MM.2024.3373763

9 Rizzo, A. Photonic chips provide a processing boost for AI. Nature 640, 323-325 (2025). https://doi.org/10.1038/d41586-025-00907-5

10 Dettmers, T., Lewis, M., Belkada, Y. & Zettlemoyer, L. LLM.int8(): 8-bit matrix multiplication for transformers at scale. Advances in Neural Information Processing Systems 35, 30318-30332 (2022). https://doi.org/10.52202/068431-2198

11 Sun Y, Liu R, Bai H, et al. Flatquant: Flatness matters for llm quantization, 2025[J]. URL https://arxiv. org/abs/2410.09426.

12 Alvarez, E. et al. Introducing NVFP4 for efficient and accurate low-precision inference. NVIDIA Technical Blog (24 June 2025). https://developer.nvidia.com/blog/introducing-nvfp4-for-efficient-and-accurate-low-precision-inference/

13 Ahmed, S. R. et al. Universal photonic artificial intelligence acceleration. Nature 640, 368-374 (2025). https://doi.org/10.1038/s41586-025-08854-x

14 Hua, S. et al. An integrated large-scale photonic accelerator with ultralow latency. Nature 640, 361-367 (2025). https://doi.org/10.1038/s41586-025-08786-6

15 Xu, X. et al. Self-calibrating programmable photonic integrated circuits. Nature Photonics 16, 595-602 (2022). https://doi.org/10.1038/s41566-022-01020-z

16 Zhou, T., Jiang, Y., Xu, Z., Xue, Z. & Fang, L. Hundred-layer photonic deep learning. Nature Communications 16, 10382 (2025). https://doi.org/10.1038/s41467-025-65356-0

17 Wang, H. et al. DeepNet: scaling Transformers to 1,000 layers. IEEE Trans. Pattern Anal. Mach. Intell. 46, 6761-6774 (2024). https://doi.org/10.1109/TPAMI.2024.3386927

18 Xue, Z. et al. Fully forward mode training for optical neural networks. Nature 632, 280-286 (2024). https://doi.org/10.1038/s41586-024-07687-4

19 Zheng, Z. et al. Dual adaptive training of photonic neural networks. Nature Machine Intelligence 5, 1119-1129 (2023). https://doi.org/10.1038/s42256-023-00723-4

20 Xu, Z. et al. Large-scale photonic chiplet Taichi empowers 160-TOPS/W artificial general intelligence. Science 384, 202-209 (2024). https://doi.org/10.1126/science.adl1203

21 Chen, Y. et al. All-optical synthesis chip for large-scale intelligent semantic vision generation. Science 390, 1259-1265 (2025). https://doi.org/10.1126/science.adv7434

22 Marin, D., Chang, J. H. R., Ranjan, A., Prabhu, A., Rastegari, M. & Tuzel, O. Token pooling in vision transformers for image classification. In Proc. IEEE/CVF Winter Conference on Applications of Computer Vision 12-21 (2023).

23 Aggarwal, A., Shrivastava, A. & Gwilliam, M. Evolutionary caching to accelerate your off-the-shelf diffusion model. In Proc. International Conference on Learning Representations (2026).

24 Lin, J. et al. AWQ: activation-aware weight quantization for on-device LLM compression and acceleration. Proceedings of Machine Learning and Systems 6, 87-100 (2024).

25 Lu, R., Ge, R., Liang, H., Zhou, X. & Wang, D. ETCInfer: An Energy-efficient Thermal-aware Cooling-joint Scheduler for LLM Inference in AI Datacenters. Preprint at https://arxiv.org/abs/2609.15230 (2026).

26 Dosovitskiy, A. et al. An image is worth 16 × 16 words: transformers for image recognition at scale. In International Conference on Learning Representations (2021). https://doi.org/10.48550/arXiv.2010.11929

27 Krizhevsky, A. Learning multiple layers of features from tiny images. Technical Report (University of Toronto, 2009). https://www.cs.toronto.edu/~kriz/learning-features-2009-TR.pdf

28 Li, Y., Mao, H., Girshick, R. & He, K. Exploring plain vision transformer backbones for object detection. In European Conference on Computer Vision, 280–296 (2022). https://doi.org/10.1007/978-3-031-20077-9_17

29 Everingham, M., Van Gool, L., Williams, C. K. I., Winn, J. & Zisserman, A. The Pascal Visual Object Classes (VOC) challenge. International Journal of Computer Vision 88, 303–338 (2010). https://doi.org/10.1007/s11263-009-0275-4

30 Wang, L. et al. Learning to detect salient objects with image-level supervision. In Proceedings of the IEEE Conference on Computer Vision and Pattern Recognition, 3796–3805 (2017). https://doi.org/10.1109/CVPR.2017.404

31 Wang, R. et al. MoGe-2: accurate monocular geometry with metric scale and sharp details. Advances in Neural Information Processing Systems 38 (2025).

https://doi.org/10.52202/085713-1207

32 Oquab, M. et al. DINOv2: learning robust visual features without supervision. Transactions on Machine Learning Research (2024). https://doi.org/10.48550/arXiv.2304.07193

33 Guizilini, V., Ambruș, R., Pillai, S., Raventos, A. & Gaidon, A. 3D packing for self-supervised monocular depth estimation. In Proceedings of the IEEE/CVF Conference on Computer Vision and Pattern Recognition, 2482–2491 (2020). https://doi.org/10.1109/CVPR42600.2020.00256

34 Vasiljevic, I. et al. DIODE: a dense indoor and outdoor depth dataset. arXiv:1908.00463 (2019). https://doi.org/10.48550/arXiv.1908.00463

35 Tschannen, M. et al. SigLIP 2: multilingual vision–language encoders with improved semantic understanding, localization, and dense features. arXiv:2502.14786 (2025). https://doi.org/10.48550/arXiv.2502.14786

36 Qwen Team. Qwen2.5 technical report. arXiv:2412.15115 (2024). https://doi.org/10.48550/arXiv.2412.15115

37 Goyal, Y., Khot, T., Summers-Stay, D., Batra, D. & Parikh, D. Making the V in VQA matter: elevating the role of image understanding in visual question answering. In Proceedings of the IEEE Conference on Computer Vision and Pattern Recognition, 6325–6334 (2017). https://doi.org/10.1109/CVPR.2017.670

38 Lin, T.-Y. et al. Microsoft COCO: common objects in context. In European Conference on Computer Vision, 740–755 (2014). https://doi.org/10.1007/978-3-319-10602-1_48

39 Merity, S., Xiong, C., Bradbury, J. & Socher, R. Pointer sentinel mixture models. In International Conference on Learning Representations (2017). https://doi.org/10.48550/arXiv.1609.07843

40 Chen, J. et al. PixArt-α: fast training of diffusion transformer for photorealistic text-to-image synthesis. In International Conference on Learning Representations (2024). https://doi.org/10.48550/arXiv.2310.00426

41 Yin, T. et al. One-step diffusion with distribution matching distillation. In Proceedings of the IEEE/CVF Conference on Computer Vision and Pattern Recognition, 6613–6623

(2024). https://doi.org/10.1109/CVPR52733.2024.00632

42 Raffel, C. et al. Exploring the limits of transfer learning with a unified text-to-text transformer. Journal of Machine Learning Research 21, 1–67 (2020). https://doi.org/10.48550/arXiv.1910.10683

43 Peebles, W. & Xie, S. Scalable diffusion models with transformers. In Proceedings of the IEEE/CVF International Conference on Computer Vision, 4172–4182 (2023). https://doi.org/10.1109/ICCV51070.2023.00387

44 Kingma, D. P. & Welling, M. Auto-encoding variational Bayes. In International Conference on Learning Representations (2014). https://doi.org/10.48550/arXiv.1312.6114

45 Wu, X. et al. Human Preference Score v2: a solid benchmark for evaluating human preferences of text-to-image synthesis. arXiv:2306.09341 (2023). https://doi.org/10.48550/arXiv.2306.09341

46 Dong, Z. et al. HAWQ-V2: Hessian Aware trace-Weighted Quantization of Neural Networks. Adv. Neural Inf. Process. Syst. 33, 18518–18529 (2020).

47 Frantar, E., Ashkboos, S., Hoefler, T. & Alistarh, D. OPTQ: Accurate post-training quantization for generative pre-trained transformers. In International Conference on Learning Representations (2023).

48 Lee, C., Jin, J., Kim, T., Kim, H. & Park, E. OWQ: Outlier-Aware Weight Quantization for Efficient Fine-Tuning and Inference of Large Language Models. Proc. AAAI Conf. Artif. Intell. 38, 13355–13364 (2024).

49 Dettmers, T. et al. SpQR: A Sparse-Quantized Representation for Near-Lossless LLM Weight Compression. In International Conference on Learning Representations, 5733–5761 (2024).

50 Zhao, Y. et al. Atom: Low-Bit Quantization for Efficient and Accurate LLM Serving. Proc. Mach. Learn. Syst. 6, 196–209 (2024).

51 Kim, S. et al. SqueezeLLM: Dense-and-Sparse Quantization. In Proceedings of the 41st International Conference on Machine Learning, 23901–23923 (PMLR, 2024).

52 Ashkboos, S. et al. QUIK: Towards End-to-end 4-Bit Inference on Generative Large Language Models. In Proceedings of the 2024 Conference on Empirical Methods in Natural Language

Processing, 3355–3371 (Association for Computational Linguistics, 2024).

53 Sun, W., Li, A., Geng, T., Stuijk, S. & Corporaal, H. Dissecting Tensor Cores via Microbenchmarks: Latency, Throughput and Numerical Behaviors. IEEE Trans. Parallel Distrib. Syst. 34, 246-261 (2023). https://doi.org/10.1109/TPDS.2022.3217824

54 Yao, Z. et al. ZeroQuant: Efficient and Affordable Post-Training Quantization for Large-Scale Transformers. Adv. Neural Inf. Process. Syst. 35, 27168–27183 (2022). https://doi.org/10.52202/068431-1970

55 Abdelkhalik, H., Arafa, Y., Santhi, N. & Badawy, A.-H. Demystifying the Nvidia Ampere Architecture through Microbenchmarking and Instruction-level Analysis. In 2022 IEEE High Performance Extreme Computing Conference (HPEC), 1–8 (IEEE, 2022). https://doi.org/10.1109/HPEC55821.2022.9926299

56 He, G. & Yoneki, E. CuAsmRL: Optimizing GPU SASS Schedules via Deep Reinforcement Learning. In Proceedings of the 23rd ACM/IEEE International Symposium on Code Generation and Optimization, 493–506 (ACM, 2025). https://doi.org/10.1145/3696443.3708943

57 NVIDIA. Parallel Thread Execution ISA, version 7.4. NVIDIA CUDA Toolkit Documentation (2021). https://docs.nvidia.com/cuda/archive/11.4.0/parallel-thread-execution/index.html

58 Antepara, O. et al. Benchmark-driven models for energy analysis and attribution of GPU-accelerated supercomputing. In Proc. International Conference for High Performance Computing, Networking, Storage and Analysis, 888–904 (ACM, 2025). https://doi.org/10.1145/3712285.3759815

59 Chen, Y. et al. All-analog photoelectronic chip for high-speed vision tasks. Nature 623, 48–57 (2023). https://doi.org/10.1038/s41586-023-06558-8

60 Peng, J. et al. Optical metasurfaces for general vision processing on the edge. Nature 654, 917–925 (2026). https://doi.org/10.1038/s41586-026-10635-z

**Data availability:**

All the data generated in this study are available from the corresponding author upon reasonable request.

## Code availability：

The code that supports the simulation in this paper and other findings of this study is available upon request to corresponding authors.

## Acknowledgements:

This work is supported by Zhangjiang Laboratory.

## Author contributions:

F.H., Z.H., Y.F., and Y.L. contributed equally to this work. F.H. lead the architecture analysis with the input from Z.H., Y.F., Y.L., and P.Z.. Z.H. conceived the idea of mixed-precision quantization and pre-alignment, and developed the algorithms. Y.F. and F.H. developed and analysed the error model of photonic computing. P.Z., Y.Z., F.H, and Z.H developed the server platform. S.H., and S.Y. on behalf of Shanghai Xizhi Technology developed the PPU. Y.L. and F.H. developed and designed the abstraction and corresponding unification. Y.L. designed the experiments and led the visual presentation of results. Z.H. performed the experiments of AI tasks with the help of S.Z., S.S, A.W., H.L., P.W.. Z.H. and Y.F. designed and ran the digital twin experiments and analysed the data. Z.H., Y.L., F.H, and Y.F. processed and analysed the data. Y.F. wrote the initial version of manuscript. F.H., Y.F., Z.H., P.Z. and Y.L. wrote the paper from the help from all authors. R.L., W.C., H.C. and P.Z supervised the project.

## Competing interests:

The authors declare no competing interests.

**List of Supplementary Materials:**

Materials and Methods, Supplementary Notes 1 to 7, Figs. S1 to S10, Tables S1 to S3, references 26–60, and Movie S1.

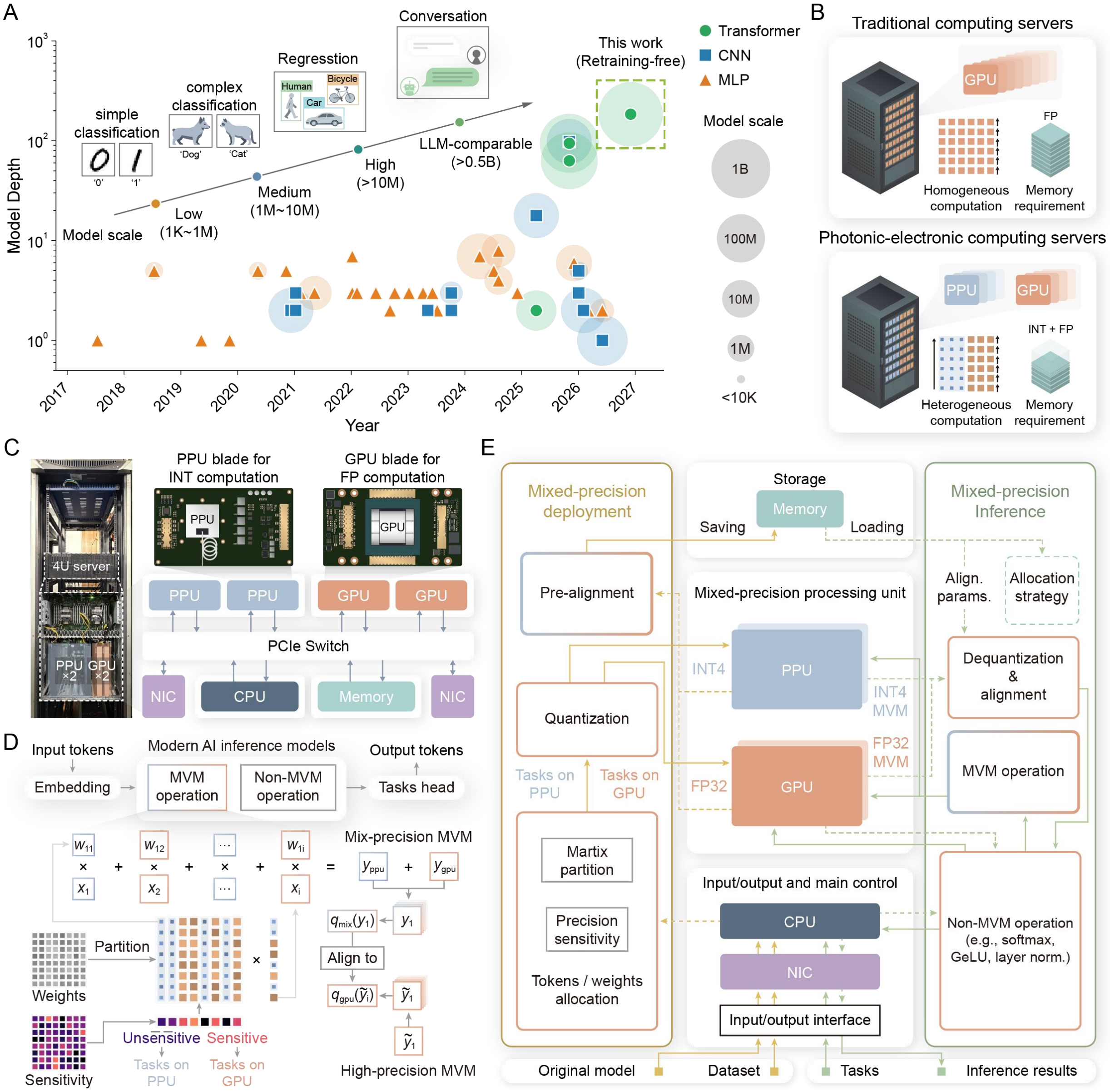

**Fig. 1 | Mixed-precision photonic-electronic computing and its server-scale implementation.** **A**, Trends in model scale and depth in photonic AI inference. LLM denotes large language model, CNN denotes convolutional neural network and MLP denotes multilayer perceptron. **B**, Comparison of conventional GPU-parallelism servers and our photonic-electronic heterogeneous computing servers. **C**, Server prototype and schematic of the hardware architecture. FP and INT denote floating-point and integer computation, respectively. **D**, Mixed-precision matrix-vector multiplication (MVM) with sensitivity-based allocation and alignment. **E**, Workflow of mixed-precision deployment and inference based on the heterogeneous computing server. GeLU denotes the Gaussian error linear unit activation.

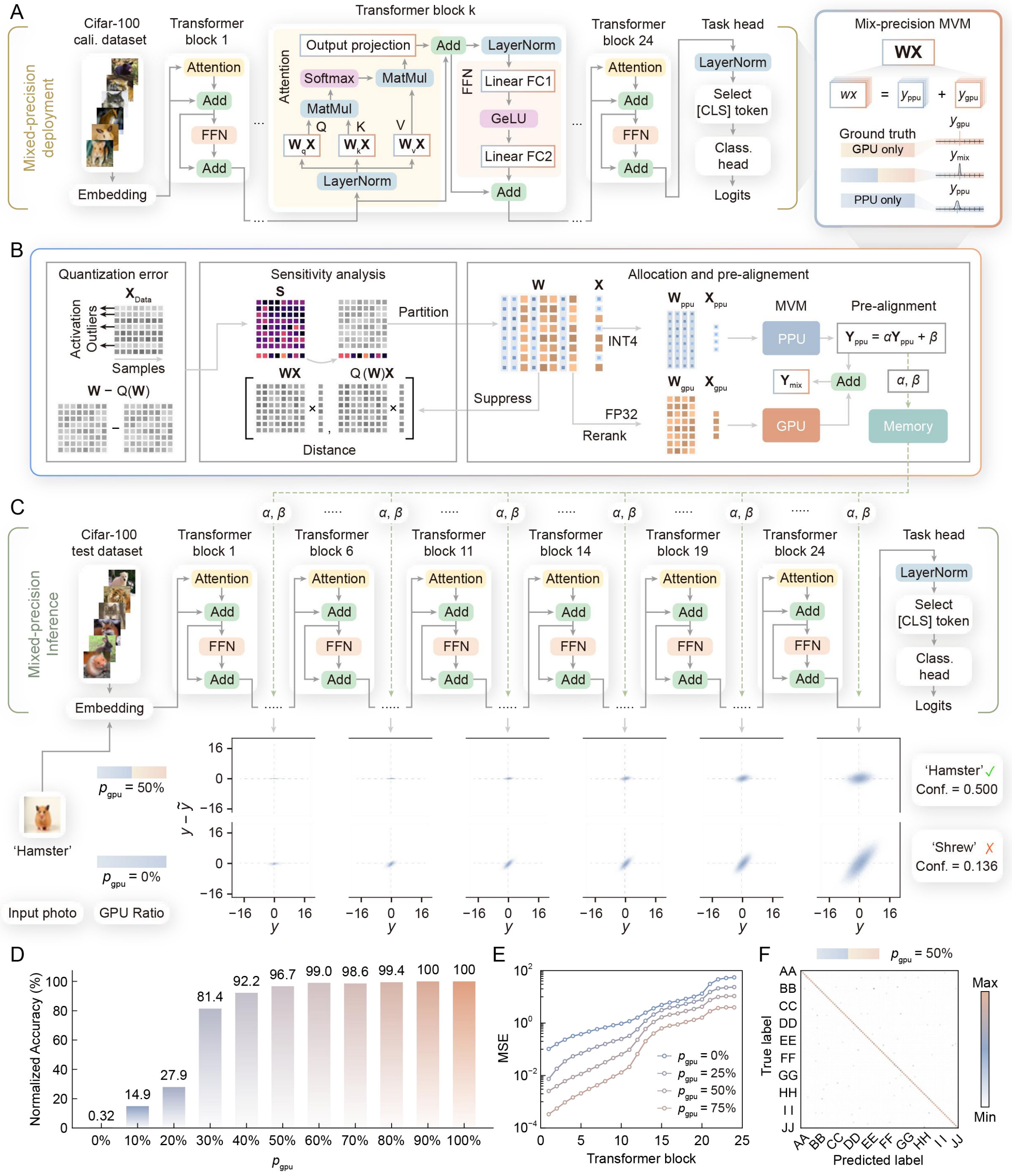

**Fig. 2 | Error control by mixed-precision MVM for deep transformer model inference.**
**A,** ViT-Large inference on CIFAR-100. Mixed-precision MVM is applied to query (Q), key (K), value (V) projections, output projection and fully connected (FC) layers across 24 transformer blocks. FFN denotes the feed-forward network and [CLS] denotes the classification token. **B,** Offline deployment workflow. Sensitivity-based allocation assigns error-sensitive weight columns to the GPU, and pre-alignment determines the scale and offset for the photonic partial outputs. **C,**

Output error distributions at selected transformer blocks for 50% (top) and 0% (bottom) GPU allocation, both with alignment enabled. **D,** Top-1 classification accuracy versus GPU allocation, with chance and FP32 performance mapped to 0% and 100%, respectively. **E,** Block-wise mean squared error (MSE) relative to FP32 at 0%, 25%, 50% and 75% GPU allocation. **F,** Classification confusion matrix at 50% GPU allocation. Rows and columns show true and predicted labels, respectively.

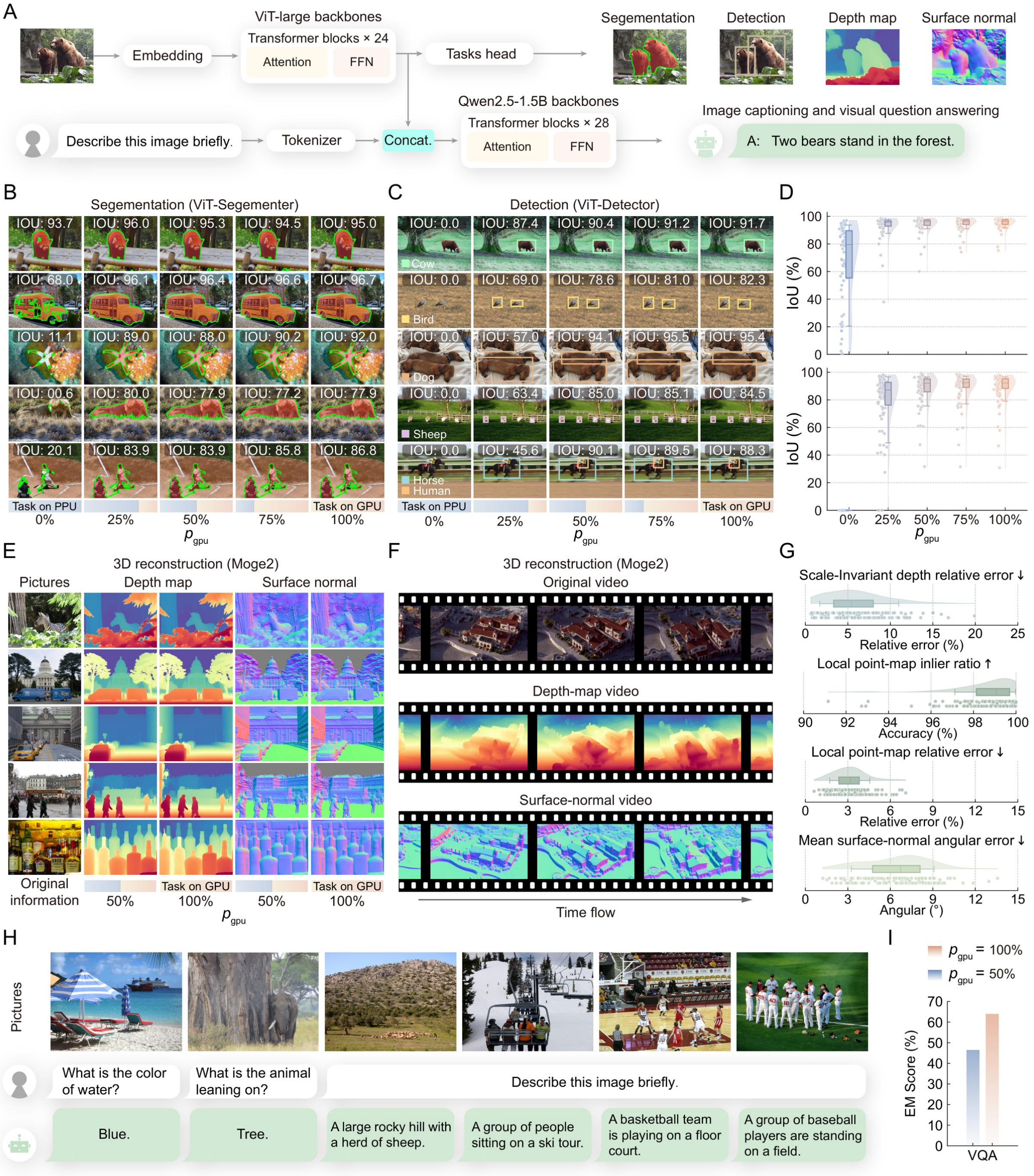

**Fig. 3 | Experimental results of visual and multimodal inference on the server.**

**A**, Architecture of a multimodal vision-language model and inference tasks. **B-D**, Segmentation and detection examples and intersection over union (IoU) scores across GPU allocation ratios. **E,F**, Depth and surface-normal predictions for 3D images and video at 50% GPU allocation. **G**, Corresponding geometry metrics relative to FP32 reference. **H,** Visual question answering (VQA) examples. **I**, Exact-match scores for visual question answering at 50% and 100% GPU allocation.

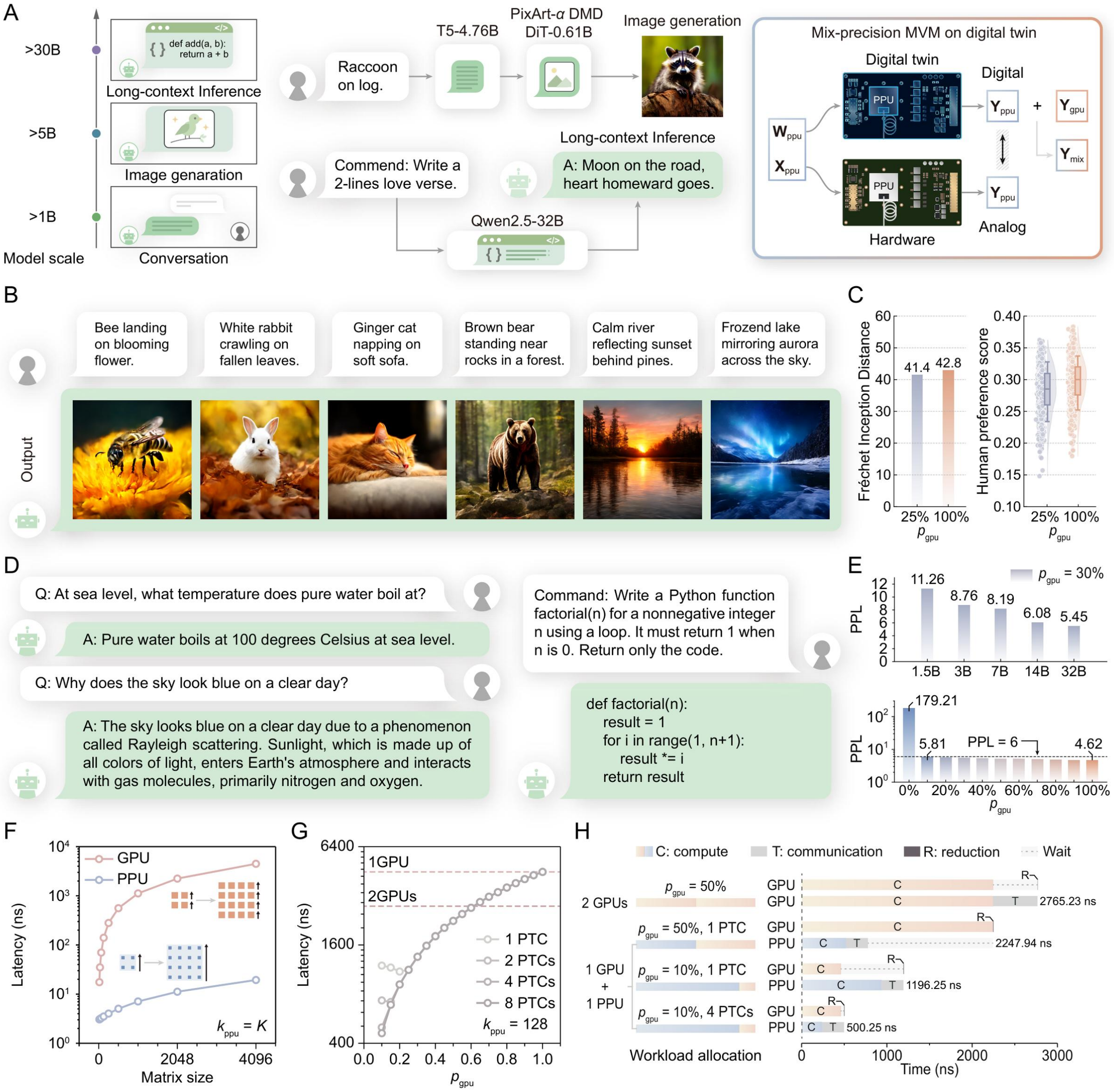

**Fig. 4 | Scalability of mixed-precision inference and GPU-PPU heterogeneous acceleration.** **A,** Development trends of representative inference tasks across model scales (left). Schematic of the hardware-calibrated digital twin (right). Workflow for evaluating the text-to-image generation and long-context language inference using the digital twin (centre). **B,** Text-to-image examples generated by a Text-to-Text Transfer Transformer (T5) encoder and a PixArt-α diffusion Transformer (DiT) trained with distribution matching distillation (DMD). **C,** Fréchet inception distance and human preference scores at 25% and 100% GPU allocation. **D,** Question answering and code generation examples from Qwen2.5-32B. **E,** WikiText-2 perplexity (PPL) across Qwen2.5 model sizes at 30% GPU allocation (top) and across GPU allocations for Qwen2.5-32B (bottom). The dashed line marks PPL = 6. **F,** Modelled MVM latency as a function of matrix size for an A100 GPU and a size-matched photonic tensor core (PTC). **G,H,** Modelled latency versus

GPU allocation and execution timelines for GPU-prallelism and GPU-PPU configurations. C, computate. T, communication. R, reduction.